\documentclass[
    aps,
    prfluids,
    onecolumn,
    amsmath,
    amssymb,
    superscriptaddress,
    floatfix
]{revtex4-2}

\usepackage{color}
\usepackage{graphicx} 

\begin{document}

\title{Beyond first contact: the influence of particle size and inertia on collision multiplicity}

\author{Kaustuv Lahiri}
\affiliation{Centre for Climate Studies, Indian Institute of Technology Bombay, Powai, Mumbai 400076, India}

\author{Pablo D. Mininni}
\affiliation{Universidad de Buenos Aires (UBA), Facultad de Ciencias Exactas y Naturales, Departamento de Física, Ciudad Universitaria, 1428 Buenos Aires, Argentina}
\affiliation{CONICET-UBA, Instituto de Física Interdisciplinaria y Aplicada (INFINA), Ciudad Universitaria, 1428 Buenos Aires, Argentina}

\author{S. Ravichandran}
\affiliation{Centre for Climate Studies, Indian Institute of Technology Bombay, Powai, Mumbai 400076, India}

\begin{abstract}
    Collision efficiencies between inertial particles and finite-sized collectors are usually computed by terminating each trajectory at first contact. When particles can rebound, as in ice-crystal collisions with graupel or in any process with incomplete sticking, every additional contact is a new opportunity for adhesion, mass exchange, or charge transfer. 
    We examine this using direct numerical simulations with inertial particles in two-dimensional flow past a cylindrical collector, treating particle inertia and particle-to-collector size ratio as independent parameters. 
    Particles are one-way coupled to the flow, follow linear Stokes drag, are tracked at sub-grid positions and, upon collision, rebound elastically from the collector surface to continue being advected by the flow. The first-collision efficiency increases with both inertia and size ratio, consistent with inertial impaction and interception. The subsequent behaviour has a complex dependence on the particle inertia and size ratio. Allowing up to $4$ collisions, we find that particles with low inertia ($\textrm{St}=0.2$ and finite size that collide at least once, may undergo up to $47\%$ additional collisions with the collector.
    In the shedding wake at $\textrm{Re} = 100$, backward collisions become more likely at higher orders, from about 4\% of first collisions to about 70\% of fourth collisions. Particle inertia thus controls access to the collector, while particle inertia and finite size jointly determine whether the first impact ends the interaction.
\end{abstract}

\maketitle

\section{Introduction}

Collisions between inertial particles and finite-sized collectors are fundamental to a wide range of natural and engineering processes \citep{maxey1983equation, guha2008transport, bec2024statistical}, including aerosol filtration \citep{hinds2022aerosol}, marine aggregate formation, ice-particle aggregation, graupel growth, and hail development. In atmospheric clouds, collision and accretion processes govern the growth of hydrometeors across a broad range of scales, from cloud droplets and drizzle to graupel and hailstones. Similar processes are also relevant for planetesimal formation \cite{Mitra2013}. Consequently, considerable effort has been devoted to understanding and parameterizing collision efficiencies in particle laden flows.

Classical theories of particle collection emphasize the role of inertial impaction. Under the Stokes drag approximation for heavy particles, particle motion is characterized by the particle response time 
\begin{equation}
    \tau_{p} = \frac{2 \rho_p r^{2}}{9 \mu} = \frac{\rho_p d^2}{18 \rho_f \nu} ,
\end{equation}
where $r$, $d$ and $\rho_p$ denote the particle radius, diameter and density respectively, $\rho_f$ is the fluid mass density, and $\mu$ and $\nu$ are the dynamic and kinematic viscosities of the carrier fluid. 

If turbulence effects are neglected, increasing the particle inertia promotes departures from streamlines and enhances collision probabilities through inertial impaction. Turner et al. \cite{turner2023critical} showed that for inviscid flows past a cylinder, the deposition efficiency exhibits a nontrivial exponential scaling near a critical Stokes number, governed by the dynamics near the upstream point. Free-stream turbulence can also significantly enhance frontal particle impaction on cylinders at moderate Reynolds numbers \cite{aarnes2019inertial}, particularly near the transition between boundary stopping and boundary interception, where the enhancement depends on both the particle size and the Stokes number. Furthermore, at high Reynolds numbers, backward collisions (on a cylinder) are governed by low-frequency wake dynamics \citep{hansson2026low}. 

Most particle-collection calculations, however, terminate a trajectory once the first contact has occurred and therefore cannot determine whether the particle might rebound, and return to collide again with the collector. Successive particle-collector bounces can modify accretion rates \citep{vallee2018inelastic}. 

When contact does not result in immediate capture, a particle that rebounds and later re-impacts the same collector undergoes another mechanically distinct contact, and therefore another potential opportunity for adhesion, mass exchange, or charge transfer. The number of resolved collisions may consequently be relevant even when the number of particles reaching the collector for the first time remains unchanged. Ice-particle collisions in mixed-phase clouds provide a natural example and a motivation for this question. In the widely studied noninductive charging mechanism, small ice crystals collide with riming graupel or soft hail in the presence of supercooled liquid water, exchange charge during contact, and subsequently separate with opposite polarities \citep{takahashi1978riming, jayaratne1983laboratory, saunders1998laboratory, Dash2001}. 

For collisions between particles with radii $R$ and $r$, the aggregation kernel is commonly expressed as 
\begin{equation}
    K = \pi(R+r)^2 E \Delta V,
\end{equation}
where $E$ denotes an aggregation efficiency and $\Delta V$ is the relative velocity between particles. Laboratory studies have shown that aggregation efficiencies remain poorly constrained and frequently require empirical specification \citep{connolly2012laboratory}, and observational analyses report aggregation rates that exceed predictions based on simplified collision theories, motivating the introduction of empirical enhancement factors \citep{karrer2020ice}. More generally, modern cloud models frequently rely on empirically prescribed collision efficiencies, aggregation efficiencies, or graupel-to-hail conversion criteria, because first-principles prediction remains difficult \citep{pruppacher1998microphysics}, and hail production is highly sensitive to assumptions regarding collection efficiency \citep{adams2014forecasting, kovavcevic2018impact}. The need for empirical tuning suggests that first-contact arguments alone may not fully capture the governing physics.

A second ingredient in this problem is the finite size of the colliding particles. Whilst for small particles of fixed density, the response time scales as $\tau_{p}\propto r^{2}$, such that increasing particle size automatically increases particle inertia, geometric interception has long been recognized as a distinct contribution to particle collection. The interception collision efficiencies for cylindrical and spherical collectors are known to depend explicitly on the particle-to-collector radius ratio and the collector Reynolds number \cite{weber1983interceptional}. Furthermore, laboratory experiments  find that the local concentration of particles depends on the particles' radius and density in independent ways \citep{Fiabane_2012}, and cloud physics parameterizations sometimes consider radius and inertia separately \cite{beard1974, pruppacher2010}. Despite this, collision-efficiency parameterizations are typically formulated in terms of the Stokes number alone \citep{pruppacher1998microphysics, pinsky2001collision, haugen2010particle}. The underlying assumption is that particle size and particle inertia are uniquely related. Measurements of graupel density, however, span nearly two orders of magnitude \citep{gilmore2004precipitation, heymsfield2010advances}, and the density of ice aggregates decreases systematically with size owing to their fractal growth \citep{schmitt2010dimensional, karrer2020ice}, such that particles of identical radius may possess very different response times. 

In this study we address these issues by retaining the complete post-impact trajectories of particles in direct numerical simulations of a flow past a finite-sized collector, while independently varying the particle response time and the particle-to-collector size ratio. Our simulations are performed in the canonical vortex-shedding regime of flow past a circular cylinder at Reynolds number $\textrm{Re} = 100$ and, for comparison, the steady separated wake at $\textrm{Re} = 40$. At ${\rm Re} = 100$, the wake exhibits coherent periodic vortex shedding while remaining predominantly two dimensional, providing a controlled environment in which particle-collector interactions can be examined without the additional complexity of a fully three-dimensional turbulent flow. Although the configuration is idealized, it captures the essential ingredients governing particle capture, including streamline deflection, stagnation, wake recirculation, and inertial impaction. 

The remainder of this paper is organised as follows. We detail the numerical methodology and setup in \S \ref{sec:methodology}. We describe the resulting flow fields and first-order collision statistics in \S \ref{sec:flow_field}. In \S \ref{sec:beyond_first_contact}, we describe how multiple collisions may occur between a particle and the collector, and define and compute measures to track the collision multiplicity.  We highlight the physical pathways that lead to multiple collisions in \S \ref{sec:pathways}, discuss the implications of multiple collisions in \S \ref{sec:discussion}, and conclude in \S \ref{sec:conclusion}.

\section{Numerical Methodology} \label{sec:methodology}

\subsection{Flow configuration}
\begin{figure}
\noindent\includegraphics[scale = 0.5]{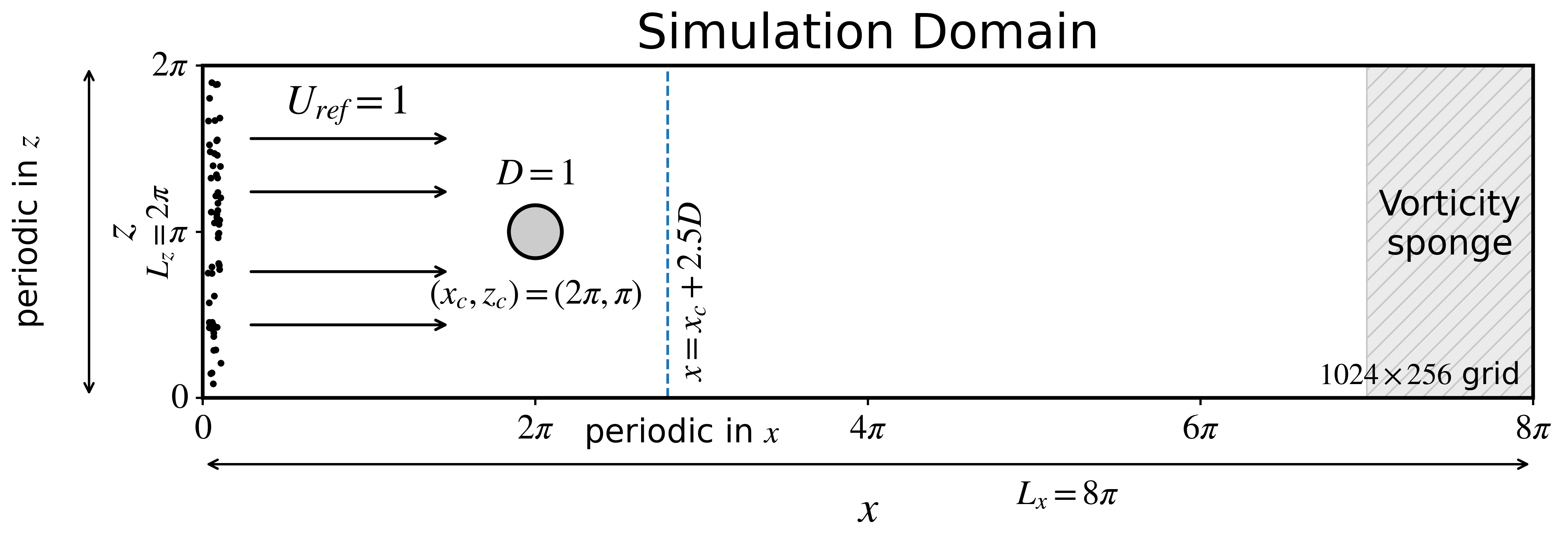}
\caption{Numerical configuration for particle-collector collisions. The inertial particles are released upstream of a fixed collector of Diameter $D = 1$ in a uniform flow $U_{0}$. The domain extends $8\pi$ streamwise and $2\pi$ transverse to the flow, with a downstream vorticity sponge employed to relaminarize the flow for the periodic boundary. Particles that cross the dashed line at $x=x_c+2.5D$ are reinjected with a random velocity at $x=0$. Collision efficiencies are evaluated as functions of particle response time and particle-to-collector size ratio. All quantities are nondimensionalised using the length scale length $L_\textrm{ref} = D$ and a velocity scale $U_\textrm{ref} = U_0$.}
\label{fig:schematic}
\end{figure}

Collision efficiency calculations are performed using direct numerical simulations of incompressible flow past a fixed cylindrical collector. The computational domain consists of a periodic rectangular box with dimensions $(L_{x}, L_{y}, L_{z}) = (8\pi, 2\pi, 2\pi)$ discretized using $(N_{x}, N_{y}, N_{z})=(1024, 2, 256)$ grid points as shown in Fig.~\ref{fig:schematic}, effectively making it a 2D system in the $x$-$z$ plane. A cylindrical collector of radius $D = 1$ is positioned at $(x,z) = (2\pi, \pi)$, corresponding to one quarter of the streamwise domain length and the center of the vertical extent. The Reynolds number, defined using the collector diameter $D = 2R$  and the free stream velocity $U_{0}$, is $\textrm{Re} = U_{0}D/\nu$ where $\nu$ denotes the kinematic viscosity. At ${\rm Re} = 100$, the wake remains laminar but exhibits periodic vortex shedding, providing a dynamically relevant environment for the particle-collector interactions; at $\textrm{Re} = 40$, we see a separated wake but no vortex shedding. In all cases, a vorticity sponge layer is employed near the downstream boundary to suppress spurious reflections and re-laminarize the flow. 
All quantities are nondimensionalised using the characteristic length $L_\textrm{ref} = D$ and the velocity $U_\textrm{ref} = U_0$. From these values, times in our simulations can be rescaled using as the unit of time $T_\textrm{ref} = L_\textrm{ref}/U_\textrm{ref}$.

\subsection{Fluid Phase}
The carrier flow is governed by the incompressible Navier Stokes equations
\begin{eqnarray}
    \frac{\partial {\bf u}}{\partial t} + {\bf u} \cdot \boldsymbol{\nabla} {\bf u} &=& - \boldsymbol{\nabla} P + \nu \nabla^{2}{\bf u} - \frac{\chi}{\eta}{\bf u} + \frac{\chi_{s}}{\eta_{s}}\boldsymbol{\nabla} \times \nabla^{-2} \boldsymbol{\omega},\\
    \boldsymbol{\nabla} \cdot {\bf u} &=& 0 ,
\end{eqnarray}
where ${\bf u}$ is the fluid velocity, $P$ is the kinematic pressure and $\boldsymbol{\omega}$ is the vorticity. The equations were solved in a periodic domain using a fully dealiased parallel pseudospectral method \citep{Mininni_2011c, Rosenberg_2020}, and a second order Runge-Kutta method in time. The boundaries of the collector and the sponge were imposed using a penalty method. In particular, the shape of the collector and the sponge were captured by the mask functions $\chi$ and $\chi_{s}$ respectively, while the associated relaxation constants are $\eta = 10^{-3}$ and $\eta_{s} = 0.025$. The flow time step $dt = 5\times 10^{-4}$ is smaller than the volume penalisation relaxation time, $dt < \eta$. 

\subsection{Particle dynamics}
One-way coupled inertial particles were introduced upstream of the collector and tracked individually throughout the simulation. The particles were treated as dilute and sufficiently small that one-way coupling (except for the collisions with the collector) remains valid. The particle velocity ${\bf v}_{p}$ is evolved according to the Stokes drag model 
\begin{equation}
    \frac{d{\bf v}_{p}}{dt} = \frac{{\bf u} - {\bf v}_{p}}{\tau_{p}} ,
    \label{eq:particles}
\end{equation}
where $\tau_{p}$ denotes the particle response time, which is varied from $0.01$ to $1$. Equation (\ref{eq:particles}) was integrated using cubic spline interpolation to obtain the fluid velocity $\mathbf{u}$ at the position of the particles, and a high order Runge-Kutta method to evolve the particles in time. Note that, as a result, particles have a larger spatial resolution than the fluid: particles can be anywhere between grid points of the Eulerian fluid grid, which will be relevant to compute collisions.

The particle Stokes number is defined using the collector radius $R=D/2$ as the characteristic length scale:
\begin{equation}
    \textrm{St} = \frac{\tau_{p}U_{0}}{R} = \frac{2\tau_{p}U_{0}}{D} .
\end{equation}
Since $U_{0}=1$ and $D=1$ in the present simulations, in dimensionless units the Stokes number reduces to $\textrm{St}=2\tau_{p}$.

We allow the particle radius $r$ and response time $\tau_p$ to be independent of each other in order to isolate the finite-radius contribution to collision efficiency from inertial effects. This separation also has an impact on the validity of the drag model considered. It is useful to define the particle Reynolds number $\textrm{Re}_{p}$ which, based on the particle response time, particle density $\rho_p$ and slip velocity ${\bf u} - {\bf v_p}$ is given by
\begin{equation}
    \textrm{Re}_{p} = \left(\frac{18\tau_{p}}{\nu}\right)^{1/2}\left(\frac{\rho_{f}}{\rho_{p}}\right)^{1/2}|{\bf v}_{p}-{\bf u}| .
\end{equation}
It is possible for particles with the same response time ($\tau_{p}$) to be in the nonlinear drag regime depending on their density ($\rho_p$). Limitations of the particle model, specifically associated with the choice of using linear drag, are worth pointing out especially for the cases with larger $\textrm{St}$, and will be discussed later.

\subsection{Finite particle size and collision criterion} \label{sec:collision_criterion}

For a fixed collector radius $R$, and a particle of radius $r$ (with a size factor $s_{f}=r/R$), a collision is deemed to occur when the distance between the centers of the particle and the collector is smaller than the sum of their radii,
\begin{equation}
    |{\bf x}_{p} - {\bf x}_{c}| \leq R+r, \label{eq:collision_criterion}
\end{equation}
where ${\bf x}_{c}$ and ${\bf x}_p$ are the positions of the geometric centroids of the collector and the particle respectively. Note that this choice, together with particle positions being interpolated as explained above, allows us to represent collisions with resolution below the Eulerian grid of the fluid. Collisions are treated as perfectly elastic, in the limit of the total mass of the collector being much larger than the mass of the incoming particles.

Although we can consider particles of arbitrarily small radius, we limit our study to particles with radius of one grid spacing (corresponding here to $s_{f} \geq 0.05$). As the collector boundary is represented using a volume-penalization method, this choice prevents increased sensitivity to the numerical representation of the fluid-solid interface, particularly in the evaluation of near-boundary particle trajectories and collision events. Numerical convergence with different values of the relaxation constant $\eta$ and spatial resolution for this choice of $s_{f}$ is reported in Appendix \ref{app:grid}. We compare results for $s_f = 0.05$ with larger particles of $s_f=0.2$.

\subsection{Collision efficiency}

The collision efficiency is defined geometrically: i.e. it is the ratio of the number of collisions observed to the number of collisions expected in the absence of the flow,
\begin{equation}
    \epsilon = \frac{N_{collision}}{N_{in}}. \label{eq:collision_efficiency}
\end{equation}
where $N_{collision}$ is the total number of collisions and $N_{in}$ is the total number of particles injected in a sweep volume of radius $(R+r)$. This definition accounts for the increase in the collision probability associated with a larger geometric cross section and isolates the dynamical contribution of finite particle size. 

\subsection{Parameter space and resolution considerations}

The parameter space explored in this study therefore consists of two independent dimensionless quantities, namely the particle response time $\tau_{p}$ and the particle to collector size ratio $s_{f}$. We therefore report eight cases: two values of $\tau_p = 0.1, 1$ and two values of $s_f = 0.05, 0.2$ at ${\rm Re} = 40, 100$. In terms of these parameters, in the following we consider the first-contact collision efficiency and the post-impact history. All simulations are run for $t_{{\rm fin}} = 200$ flow units.

While we are interested in the fundamental aspects of the collision history, we provide here some typical dimensional values in applications as a reference, and to highlight limitations of this study.
If we consider $L_\textrm{ref} = 5$mm (such that the collector diameter is $D = 5$ mm in dimensional units, corresponding to young hailstones), then the streamwise domain length would be $12.5$ cm. The typical settling velocity of such a collector is $U_\textrm{ref} \approx 7$ m s$^{-1}$. For a collector with $D = 1$ mm in dimensional units, the streamwise domain length is $2.5$ cm, and $U_\textrm{ref} \approx 2$ m s$^{-1}$. In both cases, the Reynolds number is larger than the ones considered here ($\approx 3000$ in the former case, $\approx 170$ in the latter). Also as a reference, for collectors of $D = 1 - 3$ mm, the typical Stokes numbers for small water droplets or ice aggregates range between $0.09 - 2$, within the range considered here. However, water droplets typically have sizes of $10 - 20 \mu$m, corresponding to values of $s_f$ much smaller than those studied here. In this context, the values of $s_f$ we consider would be more relevant for ice aggregates.

\subsection{Use of generative artificial intelligence}

OpenAI ChatGPT (GPT-5.6 sol) was used to assist with the postprocessing code and manuscript formatting.

\section{Flow field characteristics} \label{sec:flow_field}

\begin{figure}
\noindent\includegraphics[scale = 0.55]{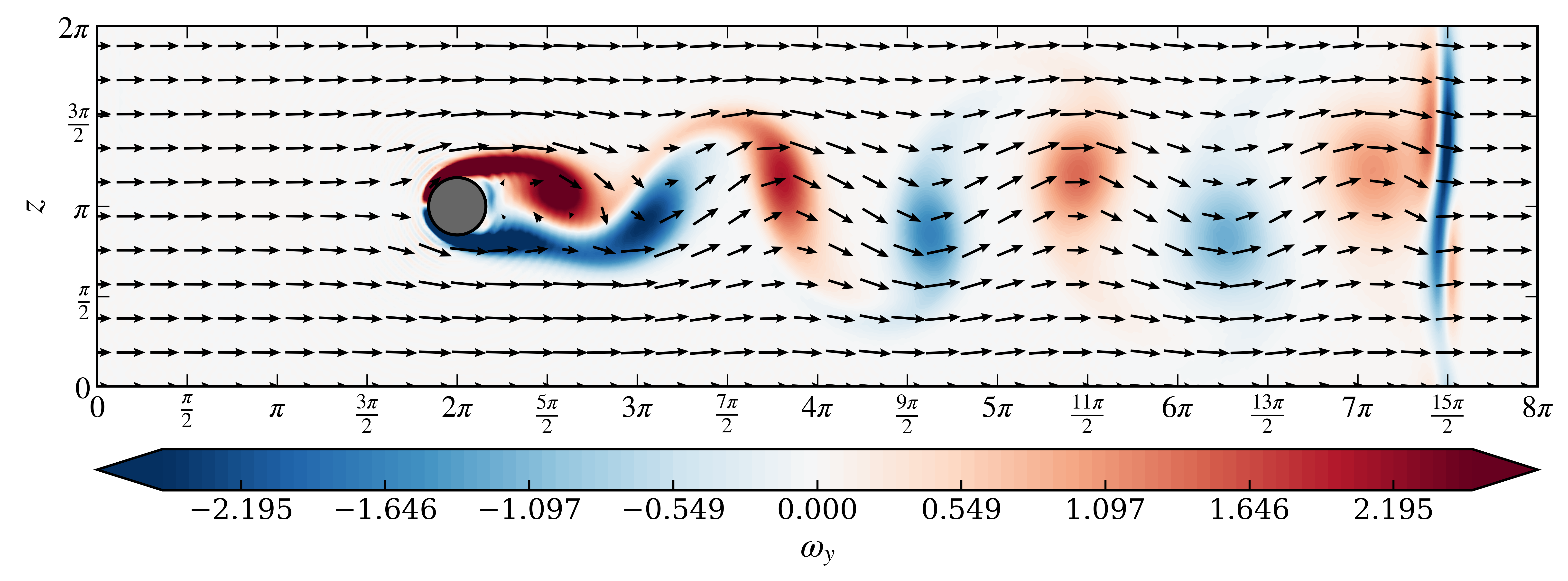}
\caption{Instantaneous spanwise vorticity field $\omega_{y}$ for flow past a circular collector at ${\rm Re} = 100$. Flow separation behind the collector generates a recirculating wake characterized by regions by negative streamwise velocity and the onset of periodic vortex shedding. The resulting gradients and coherent wake structures govern particle transport and collision dynamics by modifying the trajectories of inertial particles approaching the collector. Note the vertical vortex sheet at $x \approx 15\pi/2$ where vorticity is absorbed, and the rapid damping of vorticity downstream caused by the vorticity sponge.} 
\label{fig:omg}
\end{figure}

The carrier flow at $\textrm{Re} = 100$ exhibits the canonical wake structure associated with flow past a circular cylinder. Figure \ref{fig:omg} illustrates a representative instantaneous spanwise vorticity field. 
Upstream of the collector, the flow remains nearly uniform with a normalized velocity close to the free-stream value. As the fluid encounters the cylinder, a stagnation region develops upstream of the cylinder with accelerated flow in the flanks. Downstream of the collector, the flow separation gives rise to a recirculation zone characterized by negative streamwise velocities and the formation of a well-defined wake. The wake extends several collector diameters downstream and displays the onset of periodic vortex shedding, producing alternate regions of velocity deficit and recovery. These coherent structures generate significant spatial variations in fluid velocity and streamline curvature which strongly influence the particle transport and collision dynamics. Particles approaching the collector experience a combination of inertial deviation from streamlines and wake-induced perturbations leading to preferential collision pathways that depend on both the particle response time and particle size. The presence of the recirculation region is particularly important, as it creates zones of reduced fluid velocity and enhanced residence time thereby modifying the trajectories of particles that narrowly avoid direct interception. Consequently, both inertial impaction and finite-radius effects can contribute to the overall collision efficiency.

\subsection{First-contact collision efficiency}
Before considering multiple collisions, we first characterize the collision efficiency based solely on the first contact of particles with the collector. We define the first-contact collision efficiency as 
\begin{equation}
    E_{1} = \frac{N_{1}}{N_{in}} ,
\end{equation}
where $N_{1}$ is the number of particles that experience at least one collision with the collector (see also Eq. \ref{eq:collision_efficiency}). Each particle thus contributes at most once to $E_{1}$ irrespective of any subsequent encounters with the cylinder. 

\begin{figure}
\noindent\includegraphics[scale = 0.65]{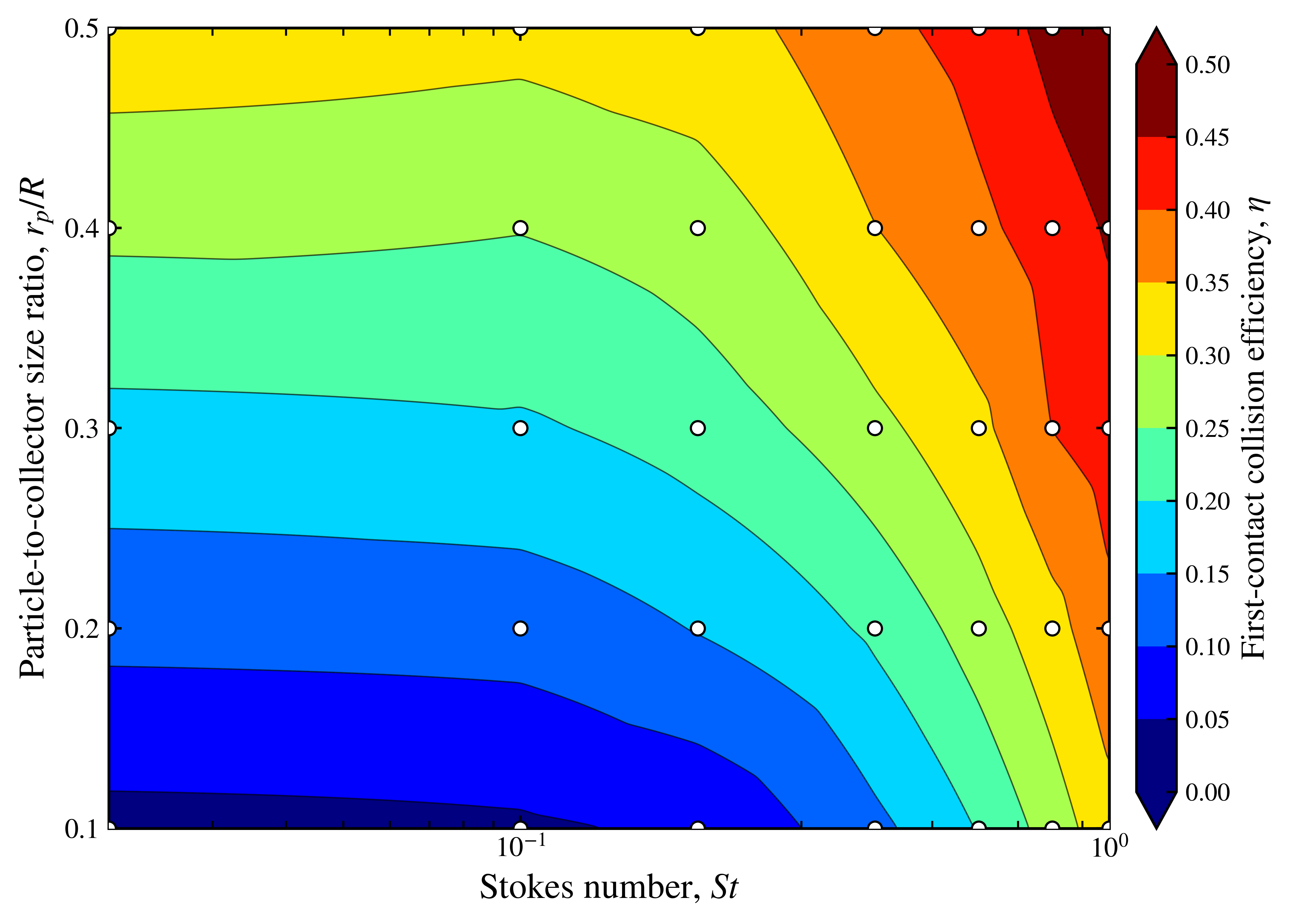}
\caption{Conventional first-contact collision efficiency $E_{1}$ as a function of particle response time $\tau_{p}$ and particle-to-collector size ratio $r/R$ at $\textrm{Re} = 100$. Each particle contributes at most once to $E_1$. White symbols indicate the simulated parameter combinations, while the filled contours provide an interpolation of the measured efficiencies across the ($\tau_{p}, r/R$) plane. As expected, $E_{1}$ increases systematically with particle inertia and geometric size. This behaviour may be compared with the probabilities of higher-order collisions to be discussed in the following sections.}
\label{collision_efficiencies}
\end{figure}

Figure \ref{collision_efficiencies} shows $E_{1}$ as a function of the particle Stokes number and $s_{f}$ at $\textrm{Re}=100$.
The first contact efficiency $E_1$ increases with both $\tau_{p}$ (or St) and $s_{f}$ which are varied independently (see \S \ref{sec:methodology}). For small $\tau_p$ and $s_f$, particles largely follow the deflected carrier-flow streamlines around the collector which results in relatively weaker collection. Increasing $\tau_{p}$ enhances inertial departure from the fluid trajectories, whereas increasing $s_{f}$ increases the range of particle-center trajectories capable of intersecting the effective collector surface. The combination of these effects produces the systematic increase in first-contact efficiency across the parameter space shown in Fig. \ref{collision_efficiencies}. 

We allow particles that collide with the collector to bounce off elastically \cite{vallee2018inelastic}. A larger $E_1$ provides no information about whether there will be additional collisions between particle and collector.

\section{Collision histories beyond first contact} \label{sec:beyond_first_contact}

The use of $E_1$ for collision efficiency is sufficient when contact terminates the trajectory or when post-impact dynamics are not of interest. In the present simulations however, a particle can separate from the collector following its first collision and subsequently return for one or more additional impacts. 
We describe next how particle trajectory records are delineated into individual collisions.

\subsection{Collision histories and collision order} \label{sec:collision_order}

Particles are injected upstream of the collector at $x=0$ (see Fig. \ref{fig:schematic}). When they have been advected far downstream of the collector (here, $2.5$ diameters downstream of $x_c$), they are reinjected at $x=0$ with a random position $z$ and freestream velocity. This allows us to obtain a larger set of particle statistics without increasing the number of particles to be tracked. We define an injection interval as the period between the injection at $x=0$ and its subsequent reinjection. During a given injection interval, we store all locations when the particle centroid obeys the collision criterion (Eq. \ref{eq:collision_criterion}) to create a `collision history'. A given particle may thus have at most as many collision histories as the number of times it is reinjected. 

However, not all the entries in a collision history correspond to discinct collisions; firstly, a particle may stay within contact of the collector for longer than a single timestep during a single collision and, secondly, we ignore grazing collisions or collisions with very small impact kinetic energy. Implementation details of how distinct collisions are extracted from collision histories are given in Appendix \ref{app:collision_methodology}.

A particle that collides with the collector once is said to have undergone a first-order collision. Since we treat collisions to be elastic, it may rebound and return to undergo an order $m=2$ collision or, if it does this repeatedly, higher order collisions. The collision order $m$ is independent of the position at which the impact occurs, and collisions of all orders are seen to occur frontally or backward (at different frequencies). Representative trajectories leading to higher order collisions are examined in \S ~\ref{sec:rear}.

Here, we study the first four collisions in each collision history (see \ref{sec:collision_order}). The total number of collisions is therefore $N_{1:4} = N_{1} + N_{2} + N_{3} + N_{4}$. The truncation at $m=4$ is justified: collisions of higher orders are increasingly rarer (see \ref{sec:multiplicity}), and collisions of order $m>4$ are exceptionally rare.

We define the order $m=4$ collision `multiplicity'
\begin{equation}
    M_{4} = \frac{N_{1:4}}{N_{1}}, \label{eq:multiplicity}
\end{equation}
which, since we have normalised with $N_1$, can be used to keep track of the importance of post-rebound collisions. 

\subsection{Higher-order collision multiplicity} \label{sec:multiplicity}
\begin{figure}
\noindent\includegraphics[scale = 0.65]{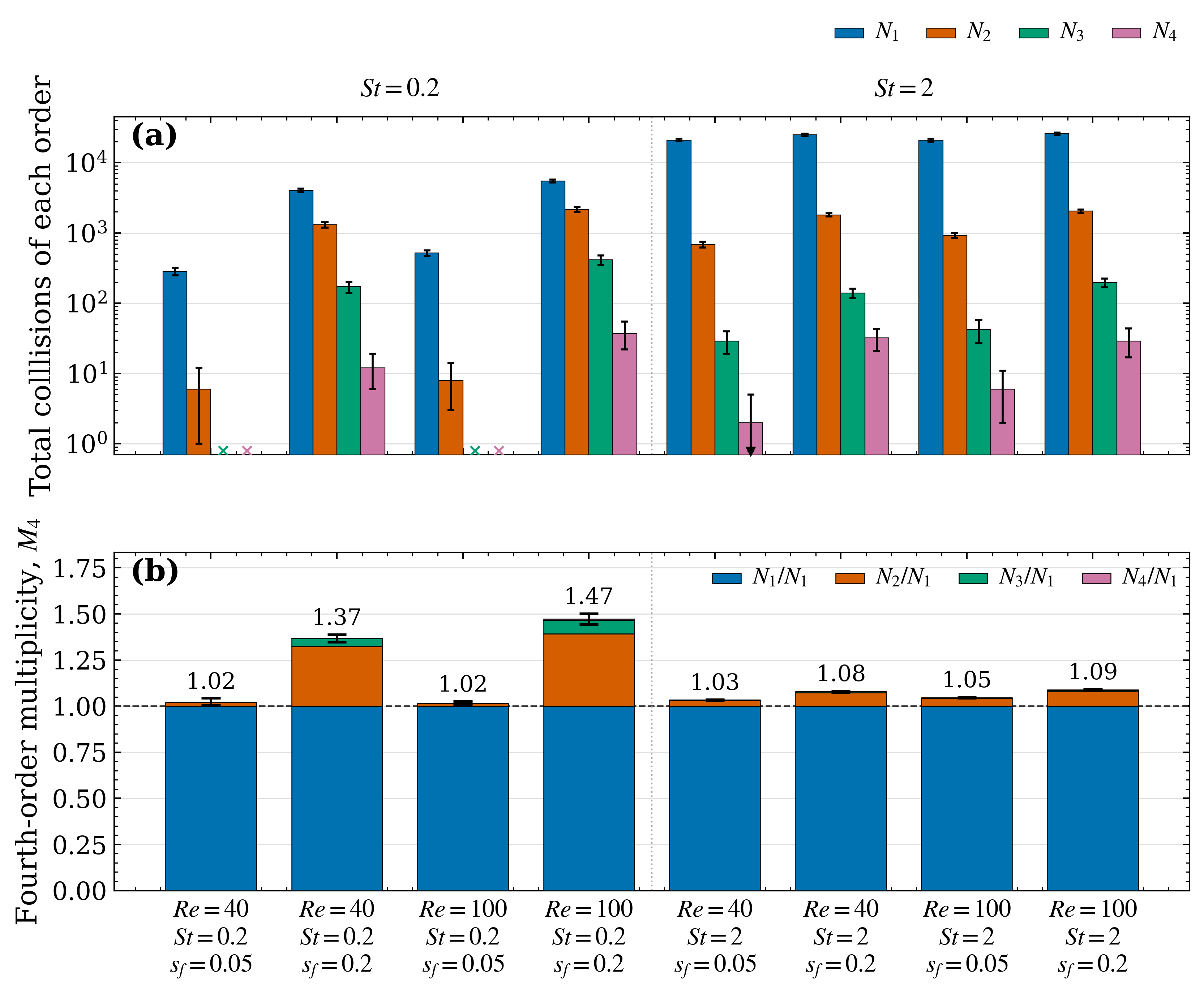}
\caption{Collision-order statistics for the eight cases. (a) Absolute collision counts $N_{m}$ of orders $m = 1,...,4$, and (b) collision counts normalized by the first-collision count, $N_{m}/N_{1}$, such that the stacked height gives the fourth order multiplicity $M_{4}=(N_{1}+N_{2}+N_{3}+N_{4})/N_{1}$. In (a), crosses denote instances with zero collisions. In both (a) and (b) error bars indicate $95\%$ confidence intervals obtained from $10000$ time-block bootstrap realizations. Statistical significance between the indicated parameter combinations was assessed using two-sided bootstrap tests, with Holm adjustment for multiple comparisons. Differences with Holm-adjusted $p<0.05$ are considered statistically significant. See text for a discussion on how distinct collisions are extracted from particle collision histories.
\label{fig:collision_histories}}
\end{figure}

Figure \ref{fig:collision_histories} summarizes the order-resolved collision histories for all eight cases in the time interval $t \in [0,200]$.
The absolute collision counts $N_m, m = 1,2,3,4$ in Fig. \ref{fig:collision_histories}(a) show that in every case, the number of collisions is a decreasing function of the collision order $m$, i.e. $N_{1}>N_{2}>N_{3}>N_{4}$ \citep[see][]{vallee2018inelastic}. We see that, as expected, particles with ${\rm St} = 2$ undergo many more collisions than particles with ${\rm St} = 0.2$ \citep[e.g.][]{haugen2010particle}; and that the collision counts vary weakly between ${\rm Re} = 40$ and ${\rm Re} = 100$ \citep{vallee2018inelastic}. We also note that, for the same St, larger $s_f=0.2$ particles have many more collisions than smaller $s_f=0.05$ particles. In fact, the maximal collision count $N_3$ is seen for ${\rm St} = 0.2, s_f=0.2$; in other words, more third-order collisions are seen for $\textrm{St}=0.2$ than for $\textrm{St}=2$.

The fourth order multiplicity $M_4$ depends on the combination of Re, St and $s_f$. For small particles with small inertia (${\rm St} = 0.2, s_f=0.05$), collision rates are similar to $E_1$ and the effect of the Reynolds number is negligible (the multiplicity is unchanged at $M_4 = 1.02$ between $\textrm{Re}=40$ and $\textrm{Re}=100$). For larger $s_f=0.2$ particles, post-rebound collisions evidently account for a notable increase in $M_4$ (see Fig. \ref{fig:collision_histories}(b)).

The strongest relative enhancement of collision rate (i.e. the multiplicity) is seen for the low-inertia, finite radius particles, with a significant Reynolds-number dependence. At $\textrm{Re}=40$ and $\textrm{St}=0.2$, $M_4$ increases from $1.02$ to $1.37$ when $s_{f}$ is increased from $0.05$ to $0.2$. 
We observe an even larger increase for $\textrm{Re}=100$, where the $M_4$ increases from $1.02$ to $1.47$ as the $s_f$ is increased from $0.05$ to $0.2$.

For the larger Stokes number ${\rm St} = 2$, the first-collision counts $N_1$ are an order of magnitude larger than for $\textrm{St=0.2}$. However, the higher order multiplicities are smaller by an order of magnitude (such that the collision counts at $m=2,3,4$ are similar).  In fact, for $\textrm{St}=2$, the maximal $M_4$ is $1.09$ for $\textrm{Re}=100$ and $s_{f}=0.2$. 

Thus, the absolute collision counts and the multiplicity are independent of each other. Furthermore, unlike for point-particle collisions \citep{vallee2018inelastic}, both the absolute collision counts and the multiplicity can be sensitive to the Reynolds number depending on the particle inertia and size ratio. The greatest sensitivity is seen for ${\rm St} = 0.2, s_f=0.2$. 

The decomposition of $M_{4}$ in Fig.~\ref{fig:collision_histories}(b) shows that second-order collisions provide the dominant correction to $N_1$. Specifically, for ${\rm St} = 0.2, s_f=0.2$, $N_{2}$ accounts for more than $80\%$ of order $m>1$ collisions, with negligible corrections from $N_3$ and $N_4$. We observe $N_2$ is largest for $\textrm{Re}=100$, $\textrm{St}=0.2$ and $s_{f}=0.2$ and, evidently, that the total number of higher-order collisions $N_{2:4}$ is a non-monotonic function of the particle size and the Stokes number.

\section{Temporal development and physical pathways} \label{sec:pathways}
Having distinguished between the absolute collision counts and higher-order multiplicities collisions, we next examine where particles undergoing higher order collisions impact the collector.

\subsection{Temporal evolution of collision counts} \label{sec:temporal}

\begin{figure}
\noindent\includegraphics[scale = 0.8]{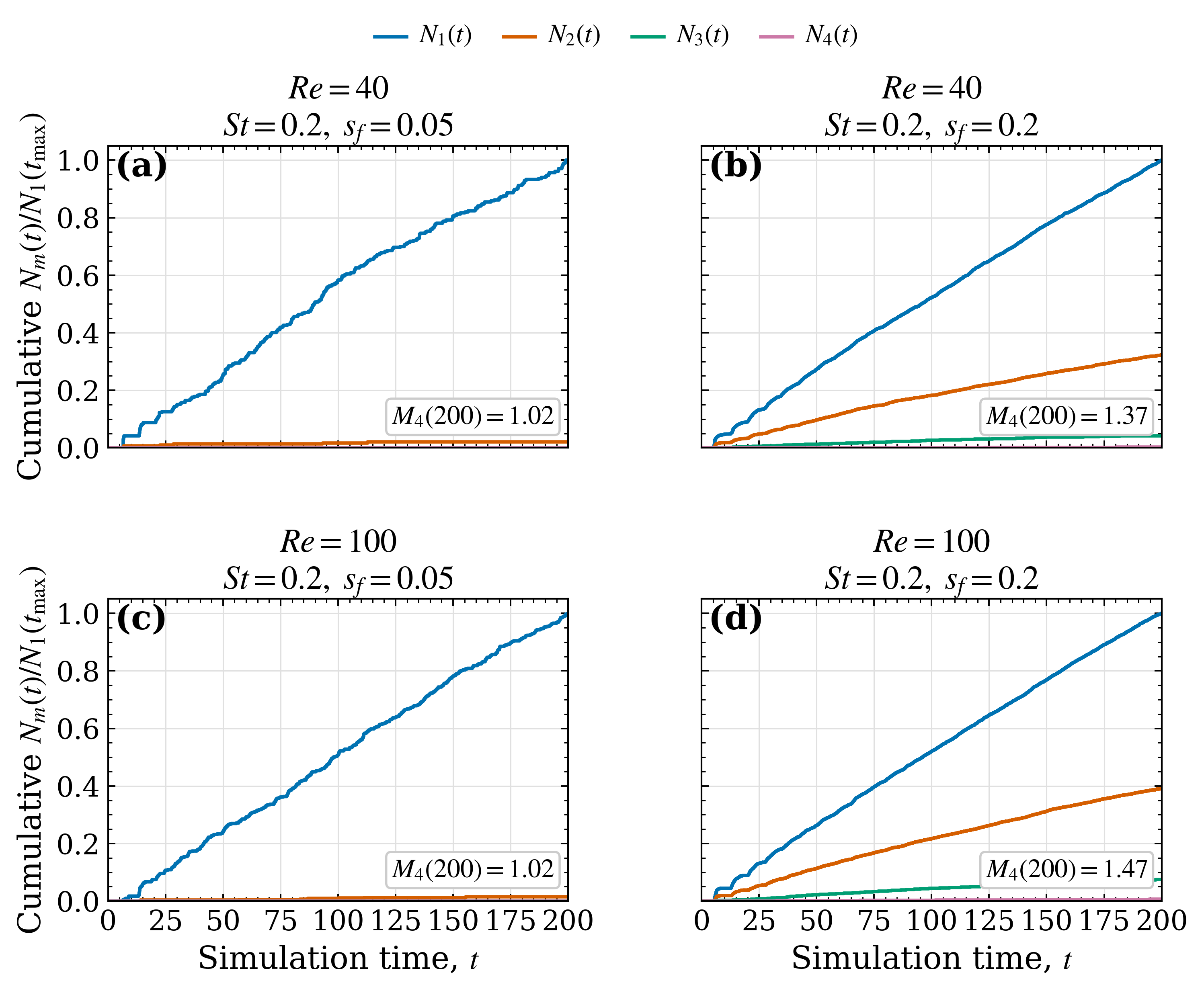}
\caption{\label{fig:cumulative_collision} Temporal evolution of the cumulative collision counts $N_m (m=1,2,3,4)$ for the four low-inertia ${\rm St} = 0.2$ cases (a) $\textrm{Re}=40$ and $s_{f}=0.05$; (b) $\textrm{Re}=40$ and $s_{f}=0.2$; (c) $\textrm{Re}=100$ and $s_{f}=0.05$; and (d) $\textrm{Re}=100$ and $s_{f}=0.2$. The cumulative counts are normalized by the final first-contact count $N_{1}(t_{\rm{fin}})$. The fourth-order collision multiplicity, $M_{4}$, is inscribed in each figure. 
Higher-order $m>1$ collisions are negligible for $s_f=0.05$ but constitute a significant fraction of the overall collision counts for $s_f=0.2$.}
\end{figure}

Figures \ref{fig:cumulative_collision} show the temporal evolution of $N_m(t)$ for ${\rm St} = 0.2$, ${\rm Re} = 40,100$ and $s_f = 0.05, 0.2$ upto $t_{\rm{fin}} = 200$. The collision counts $N_m$ are normalized by the final first-contact count $N_{1}(t_{\rm{fin}})$. The sum of the normalised counts gives the multiplicity (see Eq. \ref{eq:multiplicity}).
The collision rates, given by the slopes of the curves in Fig. \ref{fig:cumulative_collision}, are approximately constant. More importantly, for small $s_{f}=0.05$, we see very few secondary or higher-order collisions whereas, in stark contrast, particles with $s_{f}=0.2$ show a large fraction of secondary collisions and small but nonzero fractions of higher order collisions.
We note that the higher-order collisions are not an artefact of specific initial conditions, as evidenced by their continuous linear growth throughout the simulation period.

For larger inertia, $\textrm{St}=2$ (not shown), $M_{4}$ shows a significantly weaker dependence on particle size. The multiplicity is larger for larger $s_{f}$, but only modestly (see \S \ref{sec:multiplicity}). Particles with a larger response time are less able to follow the strong gradients of the velocity field and reversing motions of the separated flow, and are consequently more likely to leave the collector region following their first initial encounter.

These results identify the combination of low particle inertia and finite collision radius as the regime where the first-contact approximation is least complete. Low inertia facilitates continued interaction with the near-cylinder flow, while finite radius increases the geometrical cross-section for renewed contact. The slightly larger multiplicity at larger $\textrm{Re}=100$ further suggests a contribution from the vortex shedding in the oscillating wake, although the multiplicity alone does not isolate the mechanism or the trajectory responsible.

\subsection{Representative collision histories} \label{sec:representative}

\begin{figure}
\noindent\includegraphics[scale = .95]{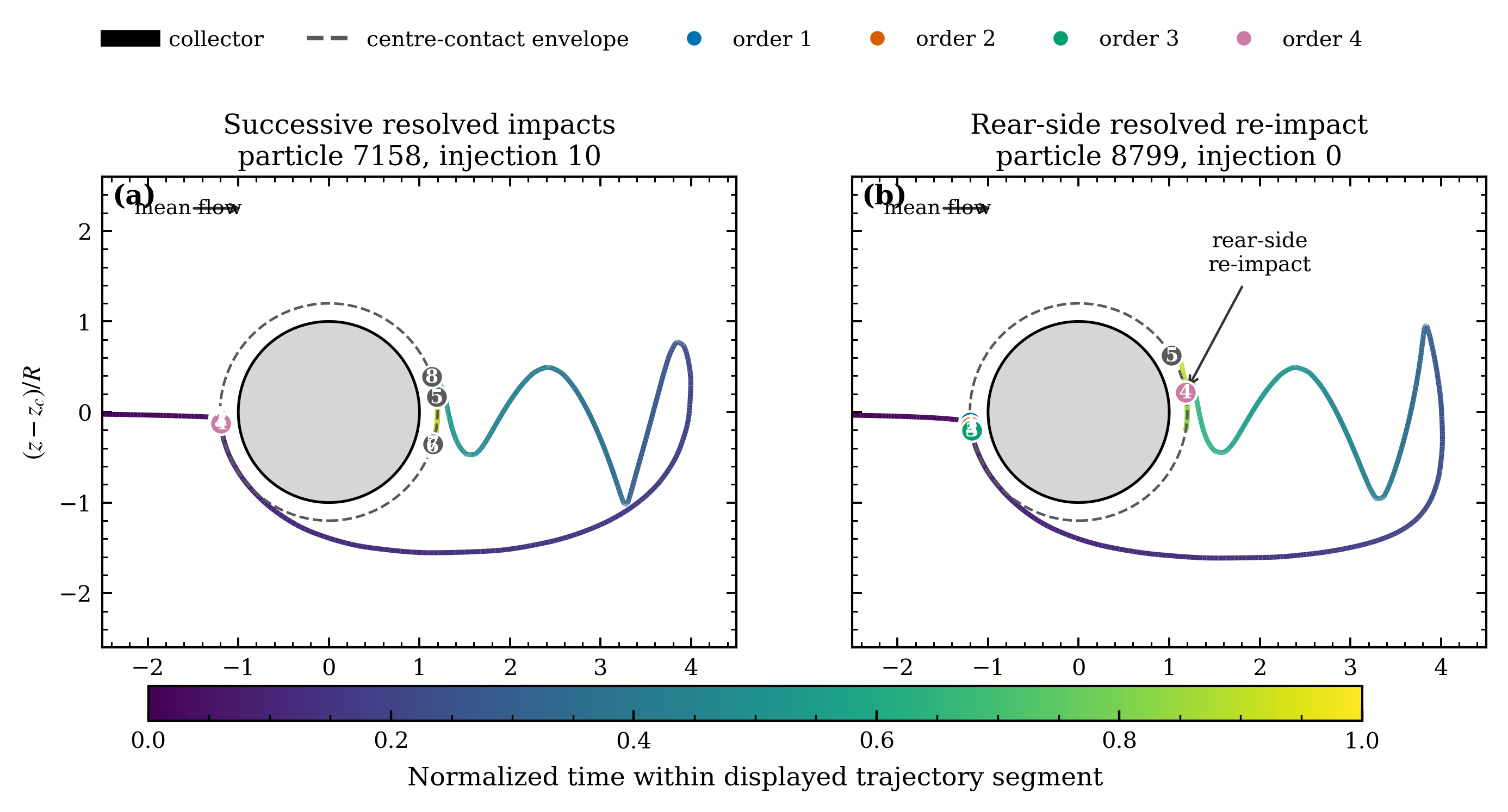}
\caption{\label{fig:collision_trajectory} Representative collision sequences for $\textrm{Re}=100$, $\textrm{St}=0.2$ and $s_{f}=0.2$. The solid gray disc represents the collector while the dashed circle is the envelope at a distance $R+r$ from the centre of the disc. Particle trajectories are coloured according to normalised (not absolute) time, and collisions of order $m$ are denoted by small numbered circles at the respective collision locations. In (a) and (b), repeated collisions (four and three collisions respectively) are seen at the front of the collector before the particle is captured by the wake and undergoes collisions with the downstream side of the collector. The arrow shows the mean flow direction.}
\end{figure}

Two representative particle collision histories, shown in Fig.~\ref{fig:collision_trajectory}, connect the individual features of the trajectories to the higher-order collision multiplicities.
The first trajectory shows several successive collisions at the leading edge of the collector. Approaching the collector from upstream, the particle interacts with the contact envelope, separates, moves around the collector and through to the downstream region and subsequently gets trapped in the oscillating wake and propelled towards the collector. The particle then collides several times with the downstream half of the collector. Since the first four collisions occur frontally, however, the backwards collisions are not counted in the statistics reported in \S \ref{sec:temporal}. 

The second trajectory illustrates a backward $m=4$ collision. The particle collides with collector near the leading edge and, having rebounded and advected downstream, gets trapped in the wake and collides with the downstream half of the collector. This collision is counted and reported in \S \ref{sec:temporal}. s
In both cases, the collisions shown satisfy all the collision criteria (to rule out grazing collisions or very weak collisions) in \S \ref{sec:collision_order}. 

\subsection{Classification of frontal and backward collisions \label{sec:rear}}
\begin{figure}
\noindent\includegraphics[scale = 0.6]{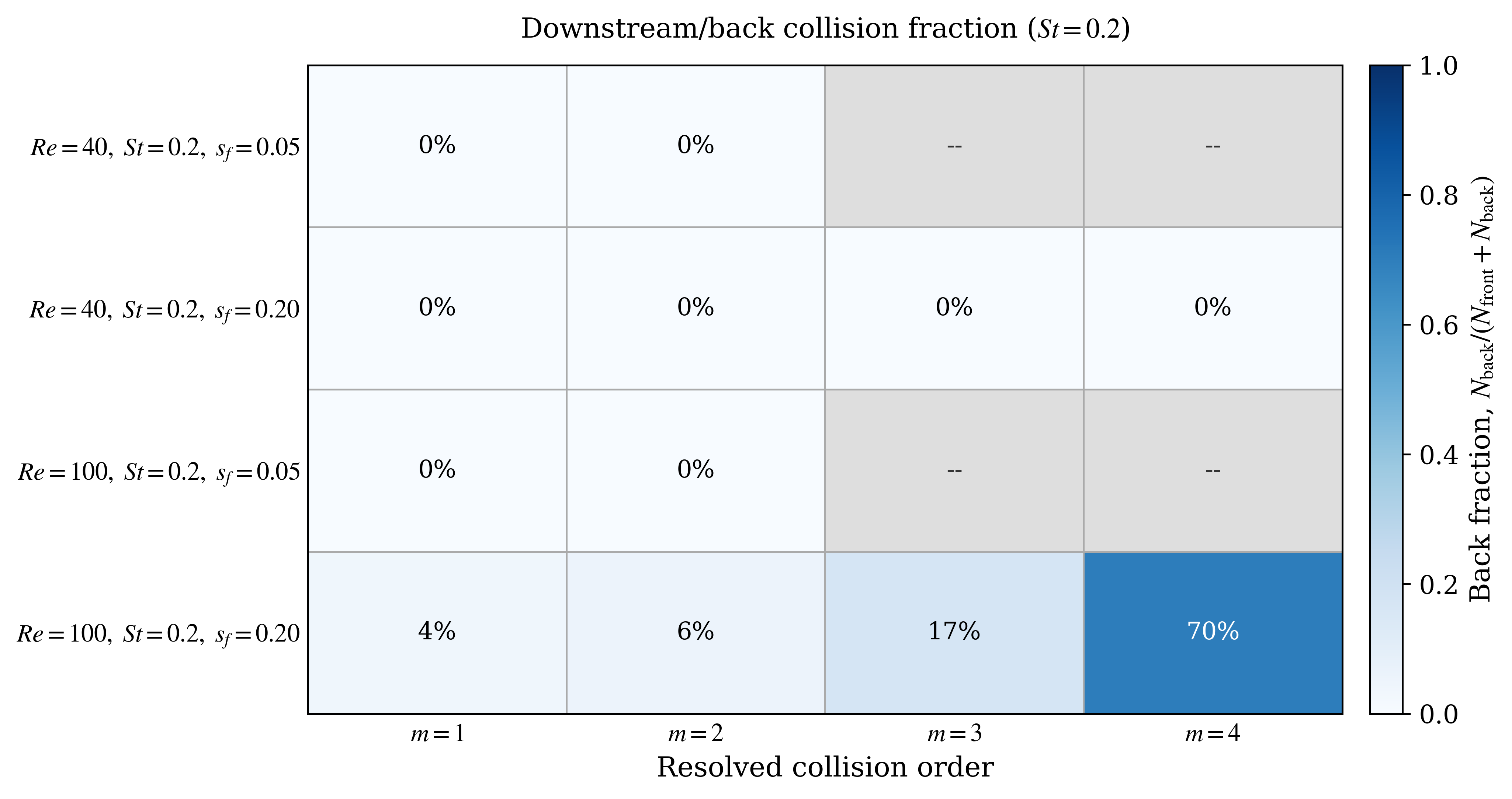}
\caption{\label{fig:collision_order} Backward fraction of resolved collisions of order $m=1,2,3,4$ for $\textrm{St}=0.2$. The rows correspond to $\textrm{Re}=40, s_{f}=0.05$; $\textrm{Re}=40, s_{f}=0.2$; $\textrm{Re}=100, s_{f}=0.05$; and $\textrm{Re}=100, s_{f}=0.2$. A value of $0\%$ means that collision episodes of that order were recorded but all occurred on the front side. A gray cell marked "--" means that none of the resolved collisions of that order occurred thus making the backward fraction undefined. These values are conditional fractions within each collision order and do not represent the relative abundance of different collision orders.}
\end{figure}

We classify an impact as frontal when its contact position satisfies $x-x_{c}<0$ and as backward when $x-x_{c}>0$. For collision order $m$, the backward fraction is then defined as 
\begin{equation}
    f_{back}^{(m)}=\frac{N_{back}^{(m)}}{N_{front}^{(m)} + N_{back}^{(m)}} .
\end{equation}
Figure \ref{fig:collision_order} shows the backward fraction as a function of the order $m$ and for the different parameters considered.
As expected, the first collision nearly universally occurs frontally, with $E_1$ therefore quantifying inertial interception by the collector. The strongest enhancement of backward collision multiplicity is seen for ${\rm Re} = 100, St=0.2, s_f=0.2$, where the fraction of backward collisions rises from $4\%$ for the first collision to $6\%$, $17\%$, and $70\%$ for the second, third, and fourth collisions respectively. Thus, whilst the first order collisions are due to frontal inertial interception, higher order collisions tend to be backward collisions due to the mechanism depicted in Fig. \ref{fig:collision_trajectory}.

In summary, we interpret the results from Figs. \ref{fig:collision_histories} -- \ref{fig:collision_order} as follows. The first collision is predominantly an upstream interception event. Particles may then rebound and re-collide with the collector either on the front or, after being advected downstream and captured by the wake, the back. Collisions of higher order are increasingly more likely to be due to wake-mediated backward collisions. Consequently, the collision efficiency $E_1$ and total collision-event rate describe different physical quantities and, especially for relatively large particles with small inertia (here, ${\rm St}=0.2, s_f=0.2$), first order collision efficiencies may undercount the total number of collisions and higher order collisions may account for a significant fraction of all collisions.

\section{Discussion} \label{sec:discussion}
\subsection{First-contact efficiency and collision multiplicity}

The conventional efficiency $E_{1}=N_{1}/N_{in}$ is a probability-like quantity as it measures the fraction of incoming particle realizations that reach the collector at least once. It is therefore the appropriate statistic when contact terminates the trajectory, either because the particle is removed numerically or because the physical model assumes immediate and irreversible capture. By construction, however, $E_{1}$ contains no information about the subsequent motion of a particle that rebounds. 

The multiplicity $M_4$ addresses the complementary question of how many dynamically distinct collision episodes are generated after a particle first reaches the collector. An increase from $M_{4}=1$ to $M_{4}=1.47$, for example, does not mean that $47\%$ more incoming particles are collected. It means that the particles which do collide generate $47\%$ more resolved collisions than would be counted by retaining only their first contacts. 

This distinction is important because the absolute first-contact count and the relative importance of post-impact motion do not vary in the same manner. The $\textrm{St}=2$ particles produce substantially more first collisions than the $\textrm{St}=0.2$ particles. Nevertheless, their multiplicities remain much closer to unity. Conversely, the low-inertia, larger radius particles have smaller absolute first-contact populations but substantially richer post-contact histories. The processes governing access to the collector and those governing retention, separation, and return after impact must therefore be regarded as related but distinct components of the collision dynamics. We show that individual particles can rebound or approach a collector from its downstream side and, more importantly, that tracking collision histories can significantly alter the total collision counts.

\subsection{Highest enhancement at low inertia finite radius}
The largest values of $M_{4}$ occur for the $\textrm{St}=0.2$, $s_{f}=0.2$ particles, with a substantial increase relative to the $s_f=0.05$ particles at $\textrm{Re}=40$, and an even greater increase at $\textrm{Re}=100$ (see \S \ref{sec:multiplicity}).

This behavior is consistent with the greater ability of low inertia particles to respond to the strongly curved, decelerating and locally reversing flow surrounding the collector. Following impact, these particles can couple comparatively rapidly to the near-surface flow instead of continuing along a predominantly ballistic trajectory. Their subsequent motion may carry them along the collector, into the separated-flow region, or through a downstream excursion leading to higher order collisions. A finite particle radius increases the geometrical contact envelope available to these trajectories and therefore increases the likelihood that a near-surface or returning path intersects the collector again. 

In comparison, for $s_f=0.05$, the multiplicities are close to unity at low St, showing that low inertia alone is insufficient to produce the rebounding collisions reported here. Particles of size $s_f=0.2$ with $\textrm{St}=2$ are also seen to have collision multiplicities only marginally greater than unity despite having significantly larger $E_1$. These particles collide once, rebound, and ballistically leave the vicinity of the collector. Thus, the combination of small inertia and large size is essential for large collision multiplicities.

\subsection{Wake-influenced collisions}
The enhancement of collision multiplicity results from more than one class of trajectory. The plots in Figure \ref{fig:collision_trajectory} show that higher order collisions can result either from surface-following trajectories that separate from the contact envelope and return after a short excursion, or from trajectories that separate entirely from the collector surface, get trapped in the wake for an extended period, and collide with the collector from the rear.

The spatial redistribution with collision order shows that while the first collision is predominantly due to inertial interception, higher order collisions are much more likely to be backward. For $\textrm{Re}=100$, $\textrm{St}=0.2$, $s_{f}=0.2$, only $4\%$ of first order collisions, but $6\%$, $17\%$ and $70\%$ of second, third and fourth order collisions happen on the downstream side of the collector.

The steady separated wake at $\textrm{Re}=40$ and the periodically shedding wake at $\textrm{Re}=100$ provide different flow environments for particle transport and trapping \cite{hansson2026low}, and the comparison between collision counts and multiplicities at $\textrm{Re}=40$ and $\textrm{Re}=100$ is consistent with the backward collisions being wake-influenced.  More detailed investigations are needed to delineate the influence of wake unsteadiness on multiple (backward) collisions. 

We note that the error bars on the higher order collision counts and multiplicities are larger than those on the lower orders (Fig. \ref{fig:collision_order}), and the precise values reported here should be interpreted cautiously. Nevertheless, the results that (a) collisions become rarer at higher orders, and (b) backward collisions become predominant at higher orders are robust.

\subsection{Implications for particle-collection models}
Our results identify when the first collision approximation is justified and when additional rebounding collisions may need to be considered. If the geometric details are irrelevant, the first collision efficiency $E_1$ is sufficient if the inertia is large enough, or if the particles are small enough. If, however, multiple collisions or the geometric details of whether collisions are frontal or backward are important, the analysis of rebounding collisions carried out herein is relevant.

For example, ice particle collisions are important in mixed-phase and cirrus clouds in the atmosphere in both the formation of graupel and hail, as well as the charge separation necessary for lightning discharges. Ice crystals may have very different mass densities depending on their growth histories. The accretional growth of hail or graupel results from the collisional fusion of ice crystals with graupel particles; charge separation requires rebounding collisions between ice and graupel particles \cite{Dash2001}. Accounting for multiple collisions can modify the accretion rate in the former and for the charge transfer per pair of ice crystal and graupel in the latter. Since the density of the colliding particles can vary, our result that the particle inertia and size independently control the collision frequency and multiplicity are relevant.

\subsection{Model scope and limitations}

We note here the limitations of our model and numerical method and their implications for the conclusions we draw from our study.
Firstly, the volume penalisation method is inherently limited by the presence of an $O(\eta^{1/2})$ boundary layer, and is known to require a sufficiently small $\eta$ and grid resolution for convergence, with known issues for higher Reynolds numbers \cite{carbou2003boundary}. We demonstrate numerical convergence in Appendix B. Extending our results to larger Reynolds numbers will require specialised treatment of the lubrication layers and/or modifications to the volume penalisation method \cite{vincent2014lagrangian, Costa2015}.

Secondly, we have assumed both a linear Stokes drag, and one-way coupling of the particles and the flow. These assumptions are strictly valid when the particles are sufficiently small and have a sufficiently low number density \cite{balachandar2010turbulent}. For larger particles, nonlinear drag models would need to be incorporated. For sufficiently large particles, the disturbance flow due to the particles themselves would need to be accounted for \cite{srinivas2025generalized}. For large enough number density, these disturbance flows would also act on other particles \cite{balachandar2010turbulent}.

Thirdly, we have assumed perfectly elastic collisions. Real collisions may involve adhesion, deformation, friction, and other interfacial phenomena that render the restitution velocity-dependent \cite{he2014hertz}. Treating these phenomena would require collision models accounting for surface properties.

\section{Conclusion} \label{sec:conclusion}
We investigated the collisions of finite-sized inertial particles with a cylindrical collector beyond the first-contact collision. We allowed the particle size and inertia (given by the Stokes relaxation time scale) to vary independently, in effect allowing particles to be of different densities relative to the fluid while remaining within the heavy particle limit.
Particles were allowed to elastically bounce off the collector and, in the background flow, return to collide with the collector repeatedly. We calculated the first contact efficiency $E_1$ and multiplicities $M_j$ of collisions of subsequent orders $j=2,3,4$. 

We found that the effects of finite size were greatest, i.e.  the largest multiplicity is seen, for particles of low inertia; specifically, for $St=0.2, s_f=0.2$, we find that the number of collisions increases by almost $50\%$. For larger Stokes numbers, whilst the number of collisions is greater, most of the collisions are the classical first-contact collisions with only about $5-10\%$ having repeated collisions.

We found that second-order collisions account for most of the multiplicity with progressively smaller contributions at higher orders. Spatially, first contact is near-universally frontal, whereas higher order collisions can occur frontally or backwards. We showed that backwards collisions may be wake-modulated and, for $St=0.2,s_f=0.2$ at $Re=100$, about $70\%$ of collisions are backwards.

These results show that the first-contact efficiency and higher-order multiplicity are independent of each other. The former increases with particle inertia, whereas the latter is influenced by the combination of particle inertia, size, and Reynolds-number-dependent wake dynamics. In particular, large particles with small inertia are most strongly affected by repeated collisions. These secondary collisions may have consequences for phenomena driven by particle collisions in the atmosphere and other settings.

\appendix
\section{Reconstruction and classification of collision histories \label{app:collision_methodology}}

In the text, when we refer to collisions, we only mean the ``proper" collisions identified following the procedure given here.

We record the time, position, particle identity, and pre-impact velocities associated with each particle-collector contact. These records are separate from the particle trajectory data which is used to reconstruct the trajectories. The particles are re-initialized at the starting of the domain once they cross a threshold $x-$coordinate of the domain. We have set the threshold at $x_{c}+2.5D$ where $x_{c}$ is the $x-$coordinate of the collector and $D$ is its diameter. We define an injection interval as the time period between two subsequent (re)-initializations for a particle. ``Proper" collisions are calculated for particles based on their collision records within a single injection interval. 

For each recorded particle-collector contact, the local outward unit normal vector is calculated from the position vector joining the collector center to the particle. The corresponding tangential direction is determined in the two-dimensional plane of motion. Using the particle velocity immediately before the elastic reflection, we calculate the normal and tangential velocity components $v_{n}$ and $v_{t}$. The incidence angle is then calculated as $\alpha=\tan^{-1}(|v_{n}|/|v_{t}|)$ measured relative to the local tangent at the surface. To characterize the energy of the impact, we define the dimensionless normal kinetic energy as $K_{n}^{*} = (v_{n}/U_{0})^{2}$ obtained by normalizing the normal component of the particle kinetic energy by the reference kinetic energy based on the free stream velocity $U_{0}$. A proper collision requires an incidence angle measured from the local tangent satisfying 
 \begin{equation}
     \alpha > \alpha_{g} = 10^{\circ} ,
 \end{equation}
and a normal impact velocity satisfying 
 \begin{equation}
    K_{n}^{*} = \left(\frac{|v_{n}|}{U_0}\right)^{2} > \left(\frac{|v_{n}|}{U_0}\right)_{min}^{2} = 10^{-4},
 \end{equation}
where $K_{n}^{*}$ is the nondimensional impact energy. Contacts below the angular threshold are classified as grazing while contacts below the normal-velocity threshold are classified as weak. These labels characterize the geometry or strength of a contact and are separate from the collision order introduced below.

Proper collisions are calculated based on three conditions.
\begin{enumerate}
    \item Between two successive collision records within an injection interval, we examine the intermediate particle positions and calculate the maximum radial displacement from the collectors contact envelope. If this displacement is greater than one grid spacing, then the successive contact is assigned to a different collision episode. When no intermediate particle position is available, we condition the collision episode separation based on $\frac{\Delta t}{\tau_{p}}>1$ and $\frac{\Delta s}{\Delta \textbf{x}} > 0.25$ where $\Delta t$ is the time elapsed between successive contacts and $\Delta s$ is the particle displacement along the collector surface. 
    \item  Once the collisions are grouped into separate episodes, each recorded contact from a collision episode is classified based on its angle of incidence ($\alpha$) and normal impact velocity ($v$). Proper collisions refer to only those collisions which satisfy $\alpha > \alpha_{g} = 10^{\circ}$ and $\left(\frac{v_{n}}{U_{0}}\right)^{2} > 10^{-4}$ where $\alpha$ is the angle between the incident velocity vector and the tangent vector to the surface of the collector at the point of contact, $\alpha_{g}$ is the grazing angle threshold,                        $v_{n}$ is the normal component of the velocity vector with respect to the surface of the collector and $U_{0}$ is the free stream velocity. We perform a sensitivity check for the chosen thresholds as shown in Appendix C.
\end{enumerate}
The thresholds used to distinguish grazing, weak and proper collisions are arbitrary criteria introduced to identify meaningful particle-collector encounters rather than universal physical constants. This thresholding is necessary to exclude extremely weak normal contacts that may contribute to the recorded population without representing a substantial impact. Since these thresholds are not uniquely prescribed by the underlying collision physics, their influence was assessed through a sensitivity analysis in which individual thresholds were varied while all the other classification parameters were held fixed (see Appendix \ref{app:sensitivity})
As an example, this methodology gives us $8118$ proper collisions from the $\sim5\times10^{5}$ raw collision records in case of $Re=100$, $St=0.2$ and $s_{f}=0.2$. This difference demonstrates why is it necessary to impose the aforementioned criteria to measure the total number of collisions rather than using all the collisions records for calculating the statistics.

\section{Sensitivity Analysis \label{app:sensitivity}}
    The distinction between contact records and resolved collisions is numerically consequential. For the primary $\textrm{Re} = 100, \textrm{St} = 0.2, s_{f} = 0.05$ case,                   
we identify $8118$ representative records corresponding to resolved proper episodes whereas more than $500,000$ additional records are classified as intra-episode recurrences. Consequently, interpreting every recorded contact state as an independent collision would overestimate the number of dynamically distinct events by more than an order of magnitude.  
    The identification of resolved proper collision episodes requires specifying minimum thresholds for the incidence angle, $\alpha$, and the normalized normal impact velocity, $|v_{n}|/U_0$. To assess the sensitivity of the resulting collision statistics to these operational criteria, we performed a one-at-a-time sensitivity analysis. The incidence-angle threshold was varied between $5^\circ$, $10^\circ$ and $20^\circ$. For each configuration, the number of resolved proper collision episodes was normalized by the corresponding count obtained using the nominal threshold ($10^\circ$). 

\begin{figure}
\noindent\includegraphics[scale = 0.6]{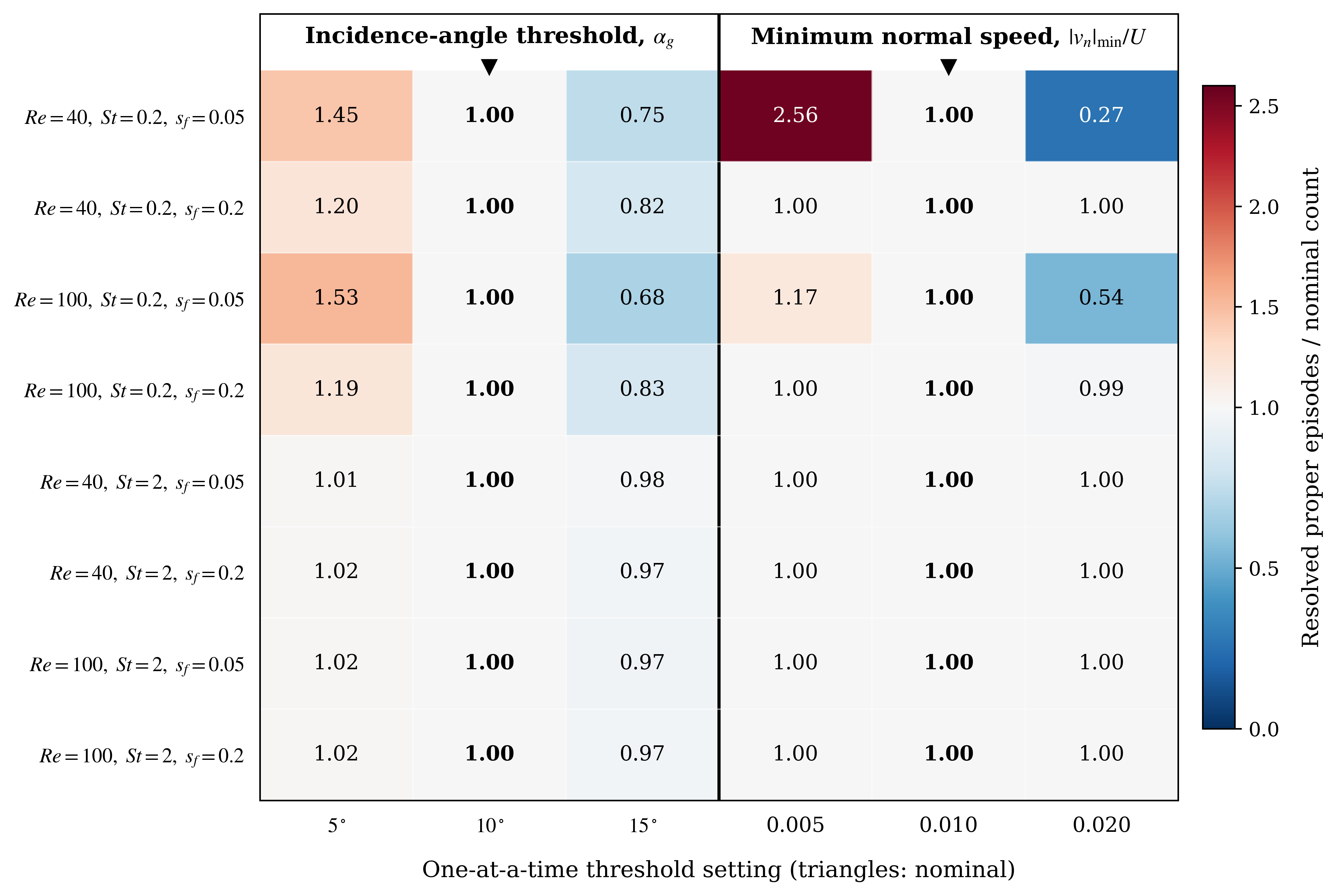}
\caption{Threshold sensitivity for $\alpha$ and $|v_{n}|/U_0$. The triangles indicate the nominal values. The heatmap shows the relative values of the total number of proper collisions normalized by the values for our analysis ($\alpha=10^{\circ}$, $|v_{n}|/U_0 = 0.01$). We find that the collision count is the most sensitive for the lowest Re and St at $s_{f}=0.05$.} 
\label{threshold-analysis}
\end{figure}
\begin{figure}
\noindent\includegraphics[scale = 1]{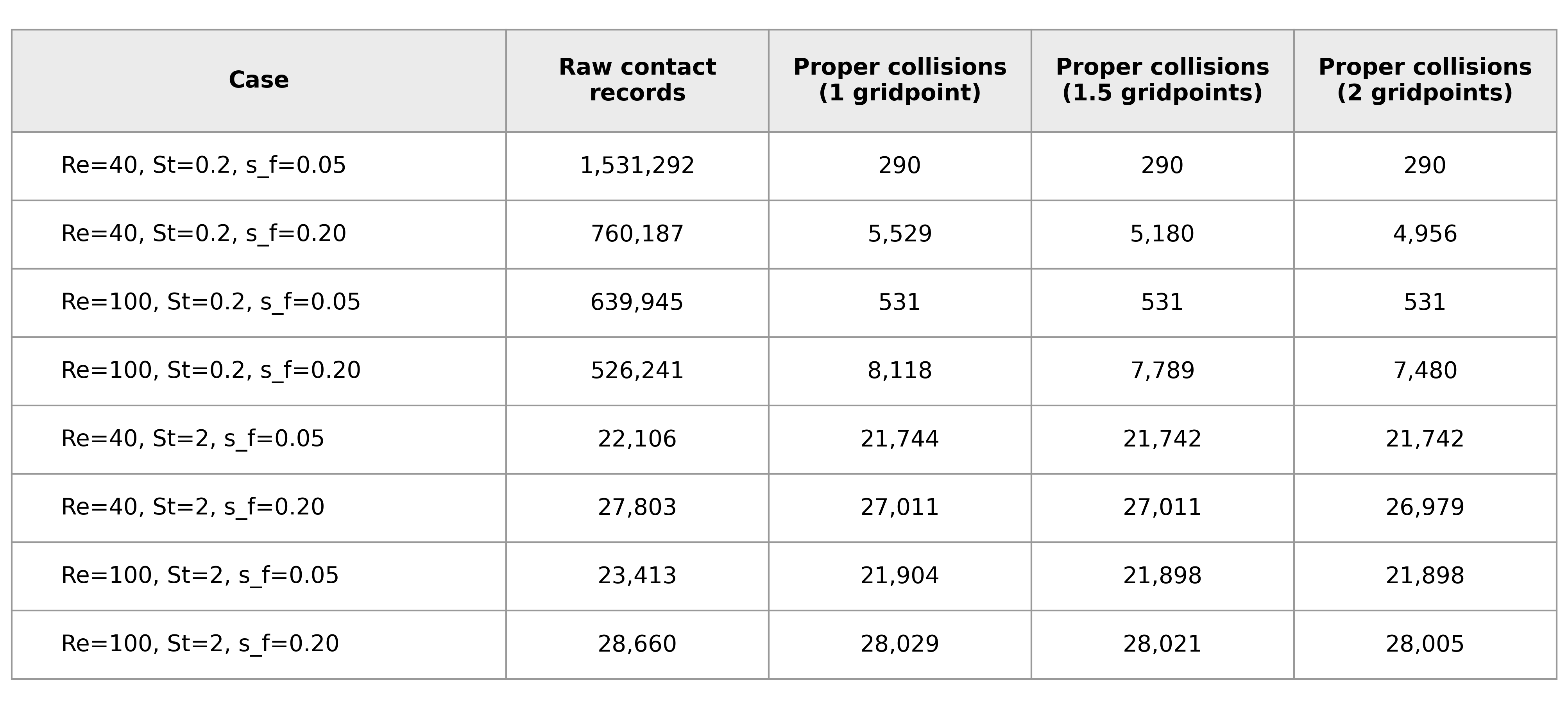}
\caption{Threshold sensitivity for all the eight cases. The proper collisions are segregated from the raw contact records based on 1, 1.5 and 2 gridpoint thresholds. The incidence angle and collision kinetic energy conditions were fixed at $10^{\circ}$ and $10^{-4}$ respectively. We find that the low Stokes, large radius cases are the most sensitive to this thresholding but the difference in the total number of collision counts is still less than $10\%$.} 
\label{threshold-analysis-envelope}
\end{figure}

Figure \ref{threshold-analysis} shows that the sensitivity depends strongly on particle inertia and size. The largest variations occur for low-inertia, minimum-size particles ($\textrm{St}=0.2, s_{f}=0.05$), indicating that a substantial fraction of their identified contacts lies near the adopted classification thresholds. For example, at $\textrm{Re}=40$), reducing the normalized normal-velocity threshold to $0.005$ increases the number of proper collision episodes by a factor of $2.56$ whereas increasing it to $0.020$ reduces the count to $0.27$ times its nominal value. In contrast, the $\textrm{St}=0.2, s_{f}=0.2$ cases exhibit substantially weaker sensitivity to the normal velocity threshold, while the high-inertia cases ($\textrm{St}=2$) remain nearly unchanged across the investigated parameter ranges. These differences demonstrate that the operational classification criteria have a greater influence on the population of weak and nearly grazing contacts in the low-inertia, minimum-size regime.   
We also performed a sensitivity test for the one gridpoint threshold for calculating the proper collisions in Fig. \ref{threshold-analysis-envelope}. It is observed that the results are the most sensitive for the low stokes, larger radius cases. However, the net change in the total collision counts is still less than $10\%$ upon doubling the threshold.  

\section{Grid-refinement assessment \label{app:grid}}
\begin{figure}
\noindent\includegraphics[scale = 0.45]{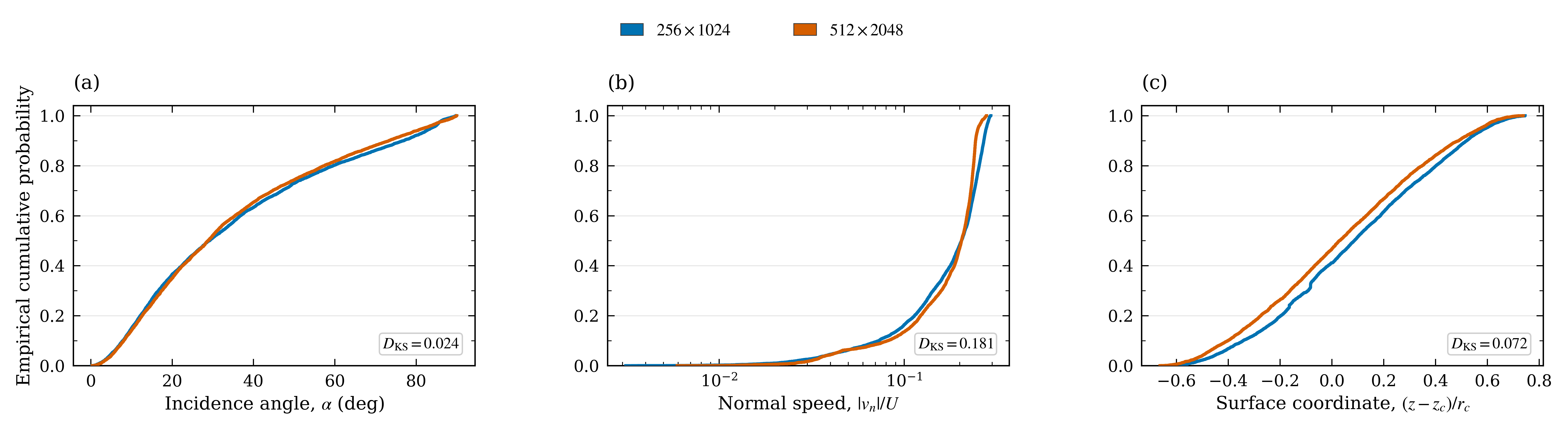}
\caption{The cumulative probability distribution of (a) incidence angle $\alpha$, (b) normalized normal velocity before collision ($|v_{n}|/U_0$), and (c) surface coordinate during contact, for $\tau_{p}=0.1$ and $s_{f}=0.2$. The coarse ($1024\times256$) cases are colored in blue and the fine ($2048\times512$) cases are colored in orange. The maximum difference between the two curves in each figure is denoted by $D_{KS}$. There is no qualitative and very little quantitative difference between the two distributions in each of the cases. $D_{KS}$ is maximum in (b) for the normal speed during contact, with a value of $0.161$. This indicates that the grid is resolved enough to capture the time evolution of the particle trajectories.} 
\label{cumulative_distribution_curves}
\end{figure}

To assess the sensitivity of particle-collector collision statistics to spatial resolution, we compared simulations performed on grids of ($1024\times256$) and ($2048\times512$) points, with the physical domain and governing parameters held fixed. Figure \ref{cumulative_distribution_curves} compares the empirical cumulative distributions of the incidence angle, normalized normal impact speed, and normalized contact position. The agreement between the two resolutions was quantified using the two-sample Kolmogorov-Smirnov distance, ($D_{KS}=\max\{|F_{c}(x)-F_{f}(x)|\}$), where $F_{c}$ and $F_{f}$ denote the empirical cumulative distribution functions obtained from the coarse and fine grids, respectively. The corresponding distances are $0.024, 0.181$, and $0.072$. While the incidence-angle and contact-position distributions exhibit relatively small differences, the normal impact speed distribution shows greater sensitivity to spatial refinement.  

\begin{figure}
\noindent\includegraphics[scale = 0.55]{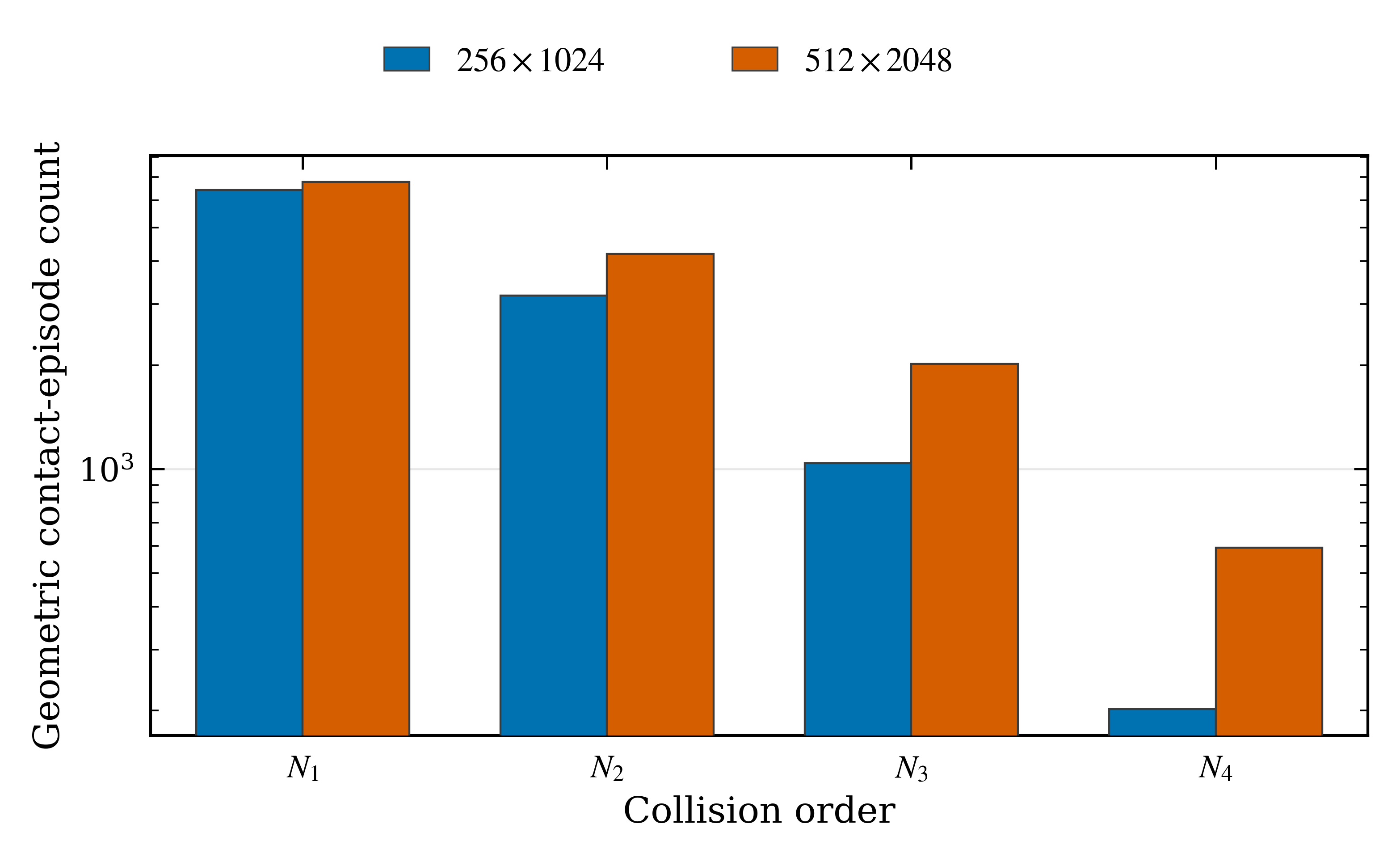}
\caption{Bar chart of the total collisions of different orders for resolutions $1024\times256$ (blue) and $2048\times512$ (orange). Even though there is some difference in the total number of collisions for the different orders, the higher order collisions still persist even in the finer case.} 
\label{bar-plot}
\end{figure}

The total number of collisions of different orders ($m = 1-4$) were also compared in Fig. \ref{bar-plot}. We find that there is some difference in the total number of collisions occurring for the different orders with a change in the resolution. However, the total number of higher order collisions only increases with a finer mesh, with the multiple rebounds persisting, indicating that increasing resolution will result in better bounds to multiple collisions but with qualitatively the same results.

\clearpage

\end{document}